\documentclass[twocolumn, times, tighten,twocolappendix, a4paper]{aastex701}
\usepackage{amsmath,amssymb}
\usepackage{txfonts}
\usepackage[T1]{fontenc}
\usepackage{graphicx,multirow,hyperref,url,color,xspace}

\begin{document}
\defcitealias{Kubota98}{K98}
\newcommand{\kubota}{{\citetalias{Kubota98}}\xspace}

\title{An improved approximation to inner radii of accretion disks}

\author[0009-0008-6724-2481]{Aishee Chakraborty}
\affiliation{Faculty of Physics and Applied Informatics, {\L}{\'o}d{\'z} University, Pomorska 149/153, PL-90-236 {\L}{\'o}d{\'z}, Poland}
\email[show]{aisheephd@gmail.com}

\author[0000-0002-8541-8849]{Andrzej Nied{\'z}wiecki}
\affiliation{Faculty of Physics and Applied Informatics, {\L}{\'o}d{\'z} University, Pomorska 149/153, PL-90-236 {\L}{\'o}d{\'z}, Poland}
\email[show]{andrzej.m.niedzwiecki@gmail.com}

\author[0000-0002-0333-2452]{Andrzej A. Zdziarski}
\affiliation{Nicolaus Copernicus Astronomical Center, Polish Academy of Sciences, Bartycka 18, PL-00-716 Warszawa, Poland} 
\email[show]{aaz@camk.edu.pl}

\begin{abstract}
A common approach to fitting X-ray spectra of accreting binaries is to use a simple, nonrelativistic blackbody disk model, {\tt diskbb}, which neglects the zero-stress inner boundary condition. Such fits yield an estimate of the inner disk radius, which is then corrected for the missing inner boundary by multiplying by a factor derived by \citet{Kubota98}. That radius is then often used to estimate the mass or spin of the central compact object, typically a black hole. We point out that this correction factor is inaccurate because it neglects general-relativistic effects, and the derived masses and spins can be correspondingly inaccurate. We derive a new, viewing-angle-dependent, accurate correction formula by fitting a set of general-relativistic disk spectra with {\tt diskbb}.
\end{abstract}

\section{Introduction}

The classical model of a geometrically thin Keplerian accretion disk around a Kerr black hole (BH) was developed by \cite{NT73}, based on the particle-motion theory of \citet{Bardeen72} in the Kerr metric \citep{Kerr63}. The model assumes the disk's inner radius coincides with the innermost stable circular orbit (ISCO) at $R_{\rm ISCO}$, where the stress vanishes. $R_{\rm ISCO}$ depends on the BH mass, $M$, and the spin parameter, $a$, defined as $a\equiv J c/G M^2$, where $J$ is the BH angular momentum. Trajectories below $R_{\rm ISCO}$ follow free fall, and their emission is neglected. If the disk surface radiates locally as a blackbody, the effective temperature profile follows from \cite{Page74}. This formalism is implemented, for example, in the {\sc XSPEC} spectral-fitting suite \citep{Arnaud96} via the model \texttt{kerrbb} \citep{Li05}, which also accounts for general relativistic (GR) photon transfer to the observer and photon capture by the black hole. The model \texttt{kerrbb} also accounts for returning radiation (\citealt{Cunningham76}; photons emitted by the disk that are bent back onto the disk), but assumes they are fully absorbed and their energy contributes to the local blackbody emission. 

A  phenomenological approximation to the accretion disk emission was proposed by \citet{Mitsuda84}. Their fully nonrelativistic model assumes that the local emission is a blackbody and that there is no zero-stress inner boundary condition, i.e., $T(R)=T_{\rm dbb}(R/R_{\rm dbb})^{-3/4}$, where $T_{\rm dbb}$ is the temperature at the apparent inner disk radius, $R_{\rm dbb}$. That was further developed into the spectral fitting model {\tt diskbb} by \citet{Makishima86}. It is commonly called a multicolor disk blackbody, though the strict general relativistic model is also of that type. In both cases, the emitting surface may not be at full thermodynamic equilibrium, in which case it is commonly assumed to be a diluted blackbody characterized by a color temperature, $T_{\rm col}\equiv \kappa T$, where $\kappa\geq 1$ is the color correction \citep{ST95, Davis19}. This correction increases the inner radius by a factor of $\kappa^2$.

Local emission of {\tt diskbb} model is assumed isotropic, so the observed flux depends on the viewing angle only through the projection effect. Its apparent inner radius is related to its dimensionless normalization, $N_{\tt dbb}$, as
\begin{equation}
R_{\rm dbb}=x d N_{\tt dbb}^{1/2}\cos^{-1/2}\!i,
\label{rin_disk}
\end{equation}
where $x\equiv 10^4{\rm cm}/1\,{\rm kpc}\approx 3.24\times 10^{-18}$, $d$ is the distance, and $i$ is the viewing angle (with respect to the disk normal). 

The {\tt diskbb} model has been widely used to fit X-ray spectra of accretion disks. However, its neglect of the inner boundary condition was a major concern.  To address this, \citet{Kubota98}, hereafter \kubota, introduced a multiplicative correction factor, $\xi$, by equating $T_{\rm in}$ of the {\tt diskbb} model with the maximum temperature of the nonrelativistic effective disk blackbody model including the zero-stress inner boundary \citep{SS73}. Its temperature profile is given by 
\begin{equation}
    T_{\rm NR}(R)=\left[\frac{3GM\dot M}{8\pi\sigma R^3}\left(1-\sqrt{\frac{R_{\rm ISCO}}{R}}\right)\right]^{1/4},
    \label{eq:t}
\end{equation}
where $\dot M$ is the BH mass accretion rate. Then, \kubota assumed that the inner temperature of the \texttt{diskbb} model equals the maximum of this profile, 
\begin{equation}
T_{\rm dbb}=\frac{6^{3/2}}{7^{7/4}}\left(\frac{3GM\dot M}{8\pi\sigma R_{\rm ISCO}^3}\right)^{1/4},
\label{eq:tin}
\end{equation}
and equated the resulting luminosity from the \texttt{diskbb} model, $4\pi R_{\rm dbb}^2\sigma T_{\rm dbb}^4$, with the luminosity from the nonrelativistic disk model (with the temperature profile of Equation \ref{eq:t}),
\begin{equation}
    L_{\rm NR}=\frac{G M \dot M}{2 R_{\rm ISCO}}. \label{LNR}
\end{equation}
It led to 
\begin{equation}
    \xi=\left(\frac{3}{7}\right)^{1/2} \left(\frac{6}{7}\right)^3 \approx 0.412, \quad R_{\rm ISCO}\approx \xi \kappa^2 R_{\rm dbb}.
    \label{xi}
\end{equation}

In an independent study, \citet{Zimmerman05} developed another {\sc xspec} model, {\tt ezdiskbb}, based on the nonrelativistic temperature profile in Equation (\ref{eq:t}) and incorporating the inner boundary condition. They performed spectral fits to X-ray spectra of three BH X-ray binaries using both {\tt diskbb} and {\tt ezdiskbb}, and, based on those fits, determined a correction factor of $\xi\approx 1/2.2\approx 0.46$, somewhat larger than \kubota's result. 

\begin{figure}
\centerline{\includegraphics[width=0.9\columnwidth]{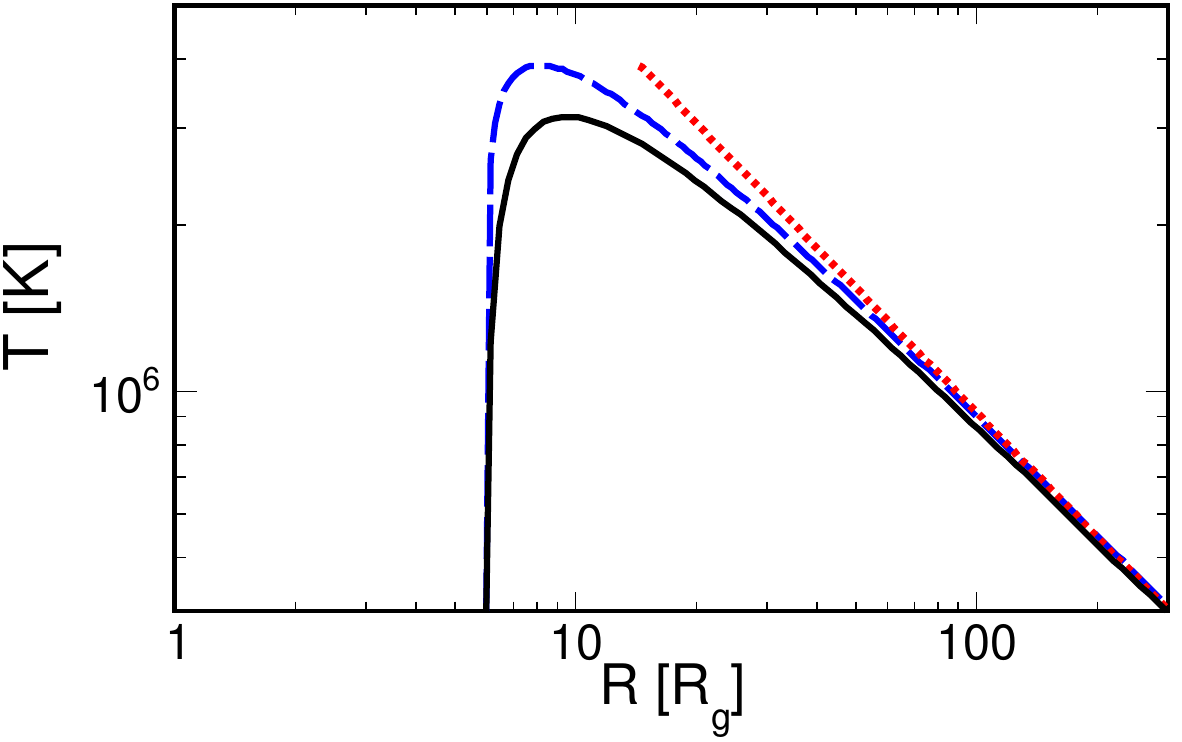}}
 \caption{Temperature profiles for $M=10\,M_\odot$, $\dot M=10^{18}$~g\,s$^{-1}$ and $a=0$, for the full GR model \citep[][solid black curve]{Page74}, the non-relativistic profile of Equation~(\ref{eq:t}) (dashed blue curve), and the corresponding {\tt diskbb} model (dotted red curve) using the \kubota correction, i.e., $R_{\rm dbb}=(6/\xi) R_{\rm g}$, and $T_{\rm dbb}$ given by Equation~(\ref{eq:tin}).
}
\label{fig:t}
\end{figure}

Figure~\ref{fig:t} compares the temperature profiles of Equation (\ref{eq:t}), of  {\tt diskbb} including the correction factor $\xi$ of Equation (\ref{xi}), and 
of the full GR model. The approximation in Equation (\ref{xi}) has been very widely used to determine ISCO radii and, from them, either BH spins (for a known mass) or mass (for a known spin). \kubota's paper now has more than 350 citations. Some recent examples of applying the $\xi$ correction of \kubota are \citet{Lalthantluanga27, Kawaguchi26, Chen26, Bhattacharya26, Haldar26}. This correction is also often used for accretion disks around weakly magnetized neutron stars, since their metric far from the stellar surface is similar to the Kerr metric; see, e.g., \citet{Saavedra26, Lavanya26} for recent applications.

On the other hand, the ISCO radius in the Kerr metric depends on $a$ as \citep{Bardeen72}
\begin{align}
&r_{\rm ISCO}=3+Z_2-{\rm sgn}(a)\sqrt{(3-Z_1)(3+Z_1+2Z_2)},\nonumber
\\
& Z_1=1+(1-a^2)^{1/3}\left[(1+a)^{1/3}+(1-a)^{1/3}\right], \label{eq:risco}\\
&Z_2=\sqrt{3a^2+Z_1^2},\nonumber
\end{align}
where, hereafter, $r$ denotes $R$ is in units of $R_{\rm g}=GM/c^2$, $-1\le a\le 1$, and $a<0$ corresponds to a retrograde disk. $r_{\rm ISCO}$ decreases from $9$ for $a=-1$ to $1$ for $a=1$. 

In Section \ref{corrections}, we compare the approximation in Equation (\ref{xi}) with the exact result in Equation (\ref{eq:risco}). Specifically, we fit spectra obtained with the exact model ({\tt kerrbb}) to the approximate model ({\tt diskbb}) and then compute the correction $R_{\rm ISCO}/R_{\rm dbb}$. Because the \kubota approximation neglects relativistic effects, using Equation (\ref{xi}) can lead to significant discrepancies, especially for high spins. We derive our own correction, which depends on the disk viewing angle. We place our results in the context of available relativistic disk models in Section \ref{discussion}. We summarize our results in Section \ref{summary}.

\section{Corrections to the apparent inner radius} \label{corrections}

\begin{figure*}
\centerline{\includegraphics[width=0.9\columnwidth]{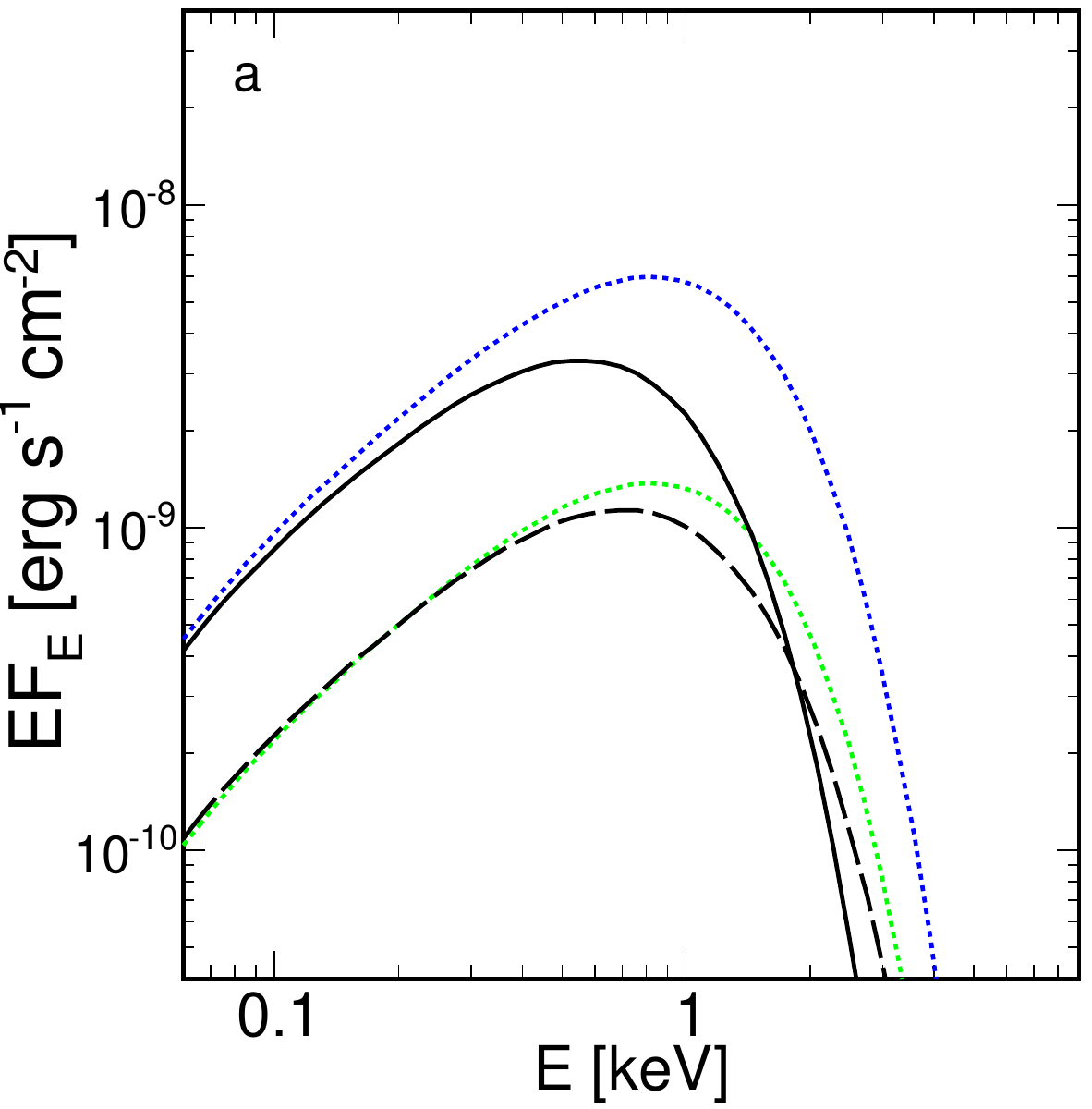}\includegraphics[width=0.755\columnwidth]{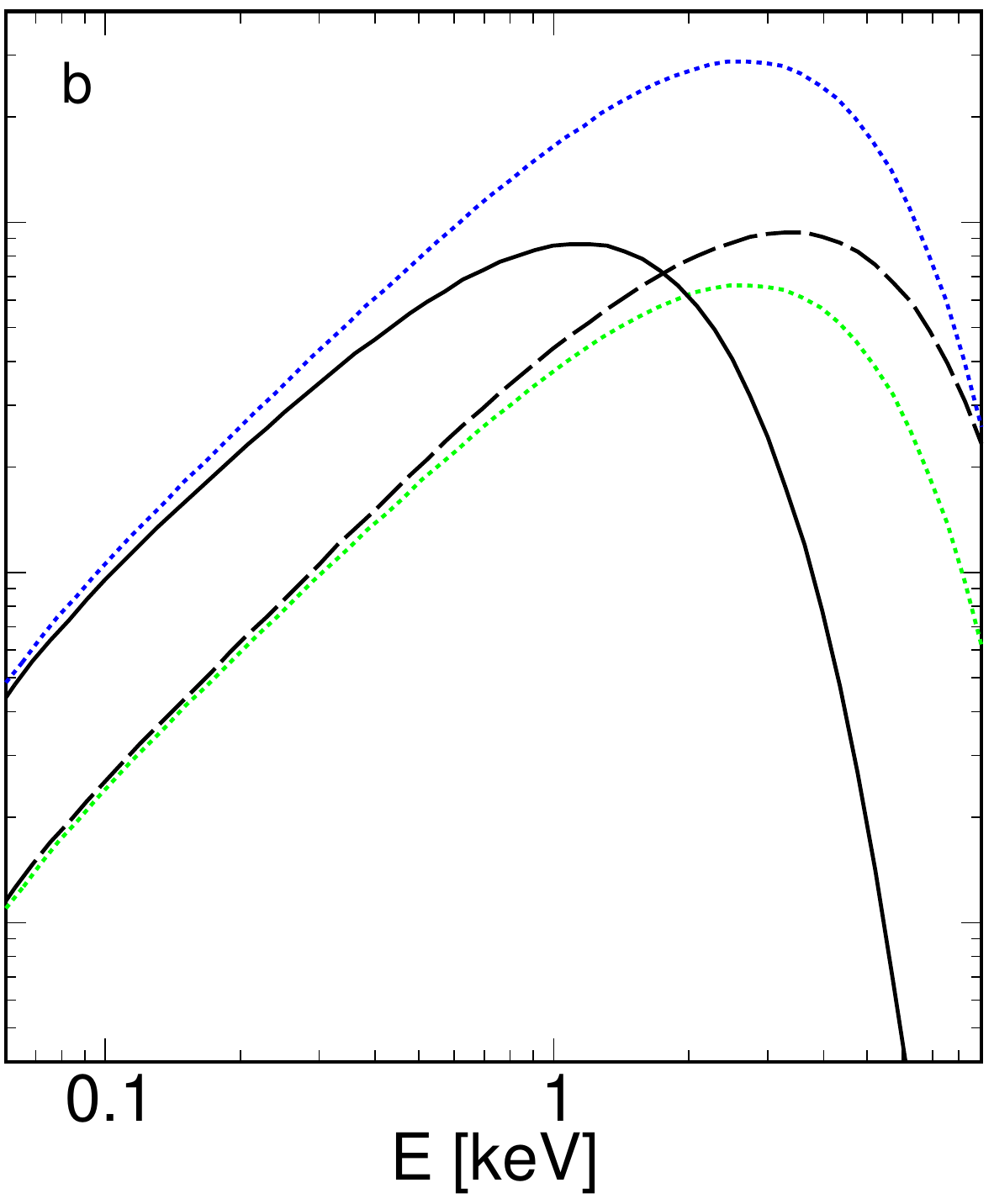}}
 \caption{Spectra of the accretion disk computed with \texttt{kerrbb} for $d=10$ kpc, $M=10\,M_\odot$, $\dot M=10^{18}$~g\,s$^{-1}$, observed at $i=12^\circ$ (solid black curves) and $i=77^\circ$ (dashed black curves), for (a) $a=0$ and (b) $a=0.998$.  The dotted lines show the {\tt diskbb} model with $r_{\rm dbb}$ and $T_{\rm dbb}$ from \kubota, given by our Equations (\ref{xi}) and (\ref{eq:tin}), respectively, for the same $d$ and $i$ (blue for $12^\circ$, green for $77^\circ$; the two curves differ only by the factor $\mu$). 
}
\label{fig:spec}
\end{figure*}

The approach of \kubota and \citet{Zimmerman05} has two limitations. First, the non-relativistic luminosity, Equation (\ref{LNR}), implies the accretion efficiency, (defined by $L=\eta\dot Mc^2$) of $\eta_{\rm NR}(a) =[2 r_{\rm ISCO}(a)]^{-1}$, which exceeds the GR value,
\begin{equation}
\eta(a)=1-\left[1-\frac{2}{3 r_{\rm ISCO}(a)}\right]^{1/2}, 
\label{efficiency}
\end{equation}
which is set by the binding energy at the ISCO \citep{Cunningham75}. The ratio $\eta_{\rm NR}/\eta \approx 1.25$--$1.50$ depending on spin. For a given spectrum, the true value of $R_{\rm ISCO}$ is (in most cases) therefore smaller than the \kubota value. Second, the observed spectrum of a relativistic disk is shaped by Doppler beaming, gravitational light bending, and gravitational and Doppler energy shifts, none of which is present in the projection-only description of \texttt{diskbb} and the $\xi$ correction of Equation (\ref{xi}). The inner disk contribution is suppressed for low-$i$ observers and enhanced for high-$i$ observers, and the apparent $T_{\rm dbb}$ is correspondingly redshifted or blueshifted; see Figure~\ref{fig:spec}.

\begin{figure}
\centerline{\includegraphics[width=0.9\columnwidth]{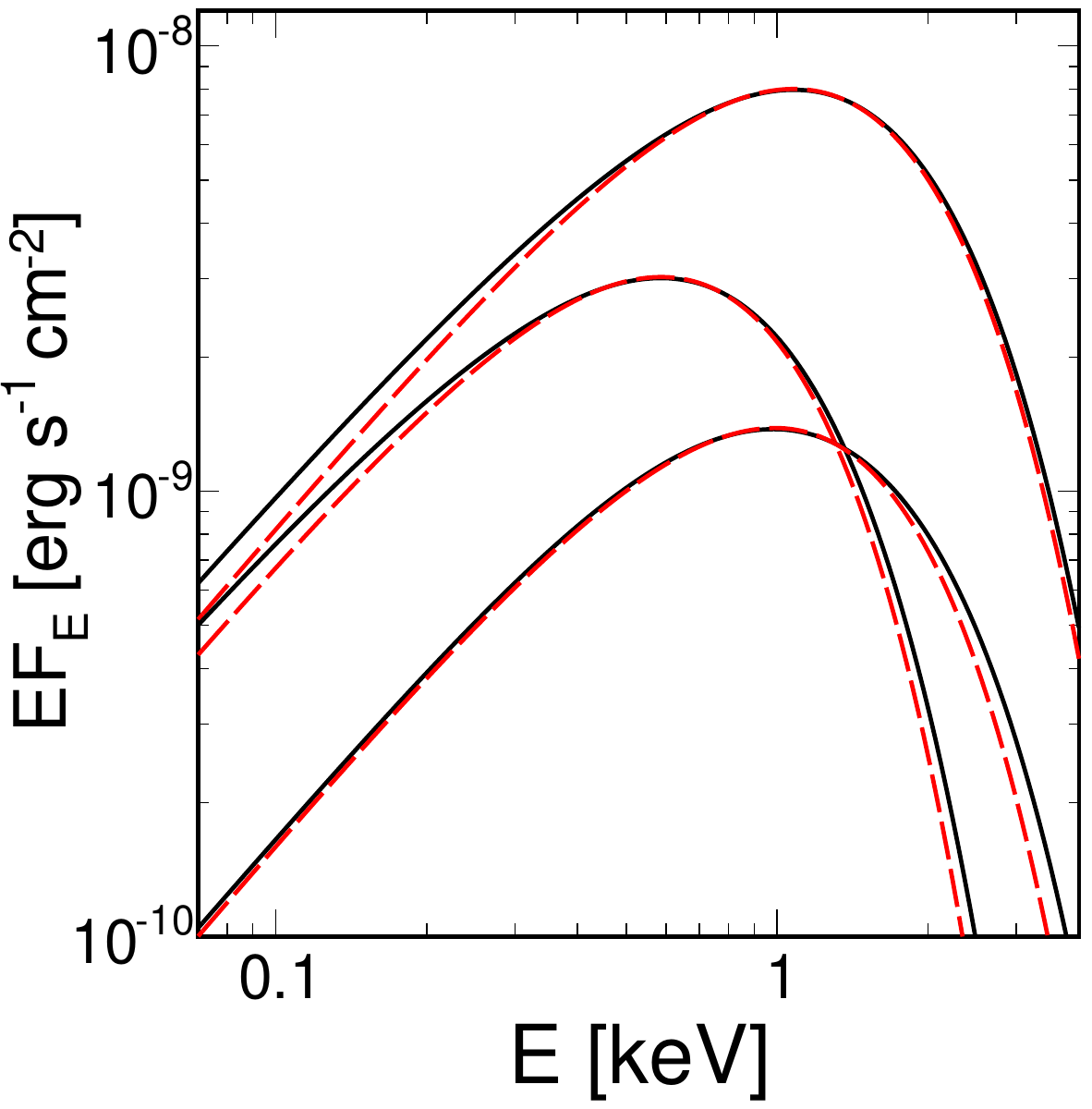}}
 \caption{Examples of our fitting the {\tt kerrbb} spectra (solid black) with the {\tt diskbb} model (dashed red). All of {\tt kerrbb} models assume $M=10\,M_\odot$, $\dot M=10^{18}$~g\,s$^{-1}$, $\kappa=1$, $d=10$ kpc and the disk extending down to the ISCO. From top to bottom, ($a$, $\mu$, $kT_{\rm dbb}$ [keV], $r_{\rm dbb}$) = ($0.98$, $0.98$, $0.46$, $8.8$), ($0.5$, $0.16$, $042$, $10.8$), ($0$, $0.84$, $0.25$, $19.8$).
 }
\label{fig:fitE}
\end{figure}

\begin{figure}
\centerline{\includegraphics[width=0.9\columnwidth]{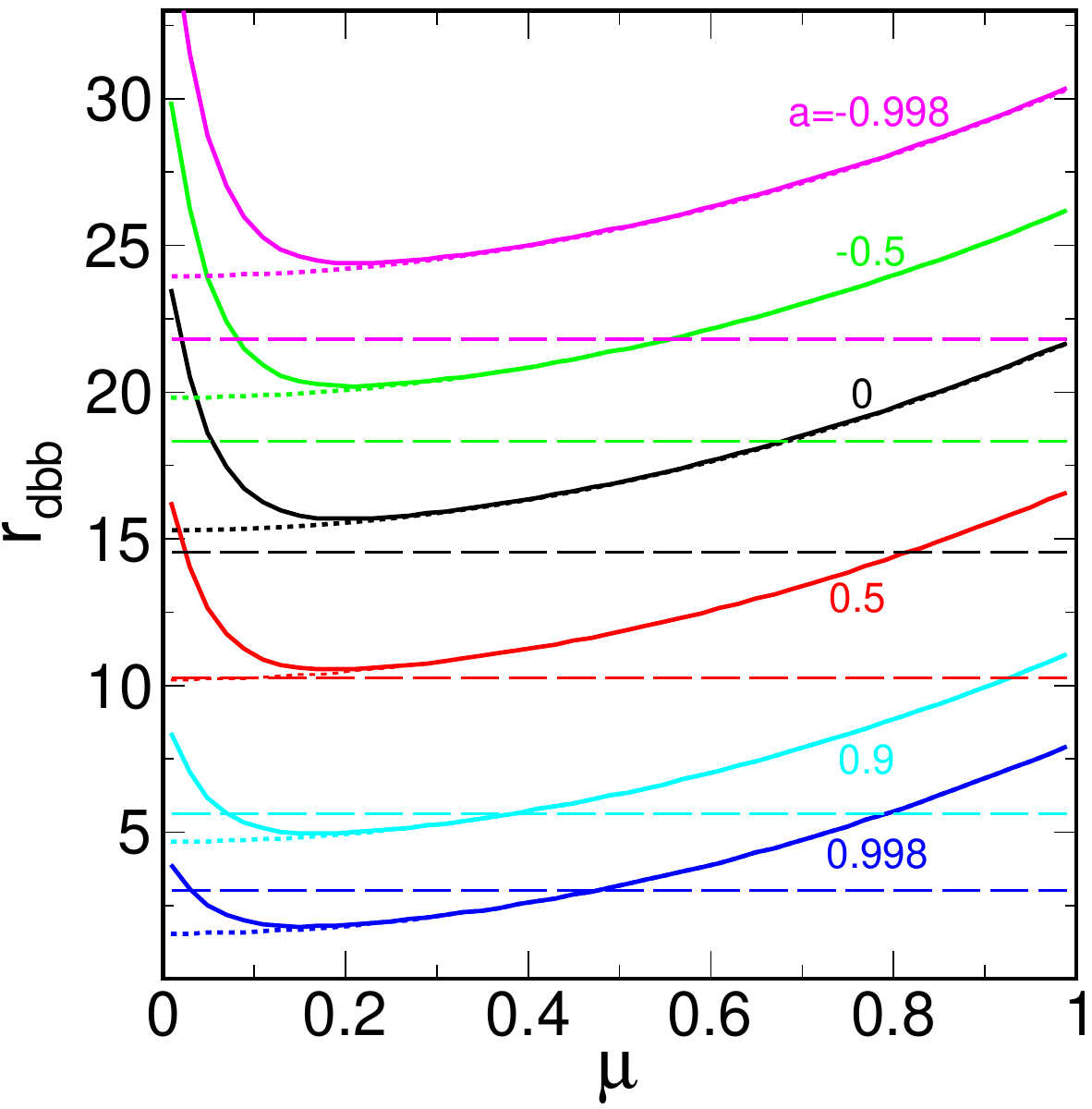}}
 \caption{Apparent inner radius $r_{\rm dbb}$ of the {\tt diskbb} model that best matches the \texttt{kerrbb} spectra with $\kappa=1$ as a function of $\mu=\cos i$ for $a=-0.998$ (magenta), $-0.5$ (green), $0$ (black), $0.5$ (red), $0.9$ (cyan), and $0.998$ (blue), from top to bottom. Solid lines show Equation (\ref{eq:fit}); dotted lines give the simplified formula for $\mu \gtrsim 0.2$; and dashed lines show the \kubota relation $r_{\rm dbb}=r_{\rm ISCO}/\xi$. 
 }
\label{fig:rin}
\end{figure}

To obtain a more accurate mapping between $r_{\rm dbb}$ and $r_{\rm ISCO}$, we fitted \texttt{kerrbb} spectra for 80 combinations of spin and cosine of the inclination, $\mu\equiv \cos i$: $-0.998\le a\le0.998$ and $0.02\le\mu\le0.98$ ($11\degr\lesssim i\lesssim 89\degr$). For each case, we located the energy $E_{\max}$ at which the spectrum peaks in $EF_E$ and fitted \texttt{diskbb} (two free parameters: $T_{\rm dbb}$ and $N_{\rm dbb}$) over the range $(0.65$--$1.65)\,E_{\max}$, minimizing $\chi^2$ computed at 1000 logarithmically spaced energies, assuming the same fractional uncertainty at each energy. Restricting the fit to the neighborhood of the peak yields a robust estimate of the apparent $T_{\rm dbb}$, on which the accuracy of the $r_{\rm dbb}$ determination crucially depends. The local temperature depends on $M$ and $\dot M$ only through the overall factor $(\dot M/M^2)^{1/4}$, which shifts the spectrum in energy and does not change $r_{\rm dbb}$. Our relations are, therefore, independent of $M$ and $\dot M$ (for a given $\kappa$). Examples of our fits are shown in Figure~\ref{fig:fitE}. A constant color correction shifts the \texttt{kerrbb} spectrum, conserving the total energy flux, and the parameters fitted to a spectrum with $\kappa \neq 1$ are $T_{\rm dbb}=\kappa\,T_{\rm dbb}^{(1)}$ and $r_{\rm dbb}=r_{\rm dbb}^{(1)}/\kappa^{2}$, where the superscript (1) denotes the values for $\kappa=1$. Equivalently, use $\kappa^{2} r_{\rm dbb}$ in the relations below. We neglect returning radiation in {\tt kerrbb}. In that model, following \citet{Cunningham76}, returning radiation is assumed to be absorbed, increasing the local temperature. Energetically, this effect is small. Even for $a=0.998$, less than $\simeq20$\% of the disk flux returns to the disk, so the temperature change is minor, and including it would change $r_{\rm dbb}$ by less than the accuracy of our fitting procedure.

In the full range of considered ($a$, $i$) values, the mapping from the true $r_{\rm ISCO}$ of {\tt kerrbb} to the apparent $r_{\rm dbb}$ of {\tt diskbb} is described to the accuracy better than 8.4\% by
\begin{equation}
\begin{split}
\kappa^2 \, r_{\rm dbb} \approx& \frac{r_{\rm ISCO}-0.71+2.25\,\mu^2}{0.346}\\
&+\left(1.05+1.54\,r_{\rm ISCO}\right)e^{-\mu/0.044}.
\end{split}
\label{eq:fit}
\end{equation}
For $\mu \gtrsim 0.2$ ($i\lesssim 78\degr$), the last term is negligible. Equation~(\ref{eq:fit}) is linear in $r_{\rm ISCO}$ and can be inverted, 
\begin{equation}
    r_{\rm ISCO}\approx \frac{\kappa^2 r_{\rm dbb}+2.05-6.50 \mu^2-1.05 e^{-\mu/0.044}}{2.89+1.54 e^{-\mu/0.044}}, \label{inversion}
\end{equation}
which simplifies to 
\begin{equation}
r_{\rm ISCO}\approx 0.346 \kappa^2  r_{\rm dbb}+0.71-2.25\mu^2\,\,{\rm for}\,\,\mu\gtrsim 0.2. 
\label{eq:appr}
\end{equation}

Figure~\ref{fig:rin} compares the relations with those of \kubota. The systematic offset between the curves, which grows toward retrograde spins, reflects the luminosity difference between the relativistic and non-relativistic disks. In addition, we find a strong dependence on the viewing angle, absent in the \kubota formula. For nearly face-on observers, relativistic effects remove part of the inner-disk emission, and $r_{\rm dbb}$ increases. For the maximally rotating retrograde case, the \kubota value is comparable to our value for $a\simeq0$. For nearly edge-on observers ($\mu\lesssim 0.1$), $r_{\rm dbb}$ increases again. This increase is due to gravitational light bending. Photons emitted from the far side of the disk are deflected over the black hole, so the disk does not disappear from view as $\mu \rightarrow 0$. The observed flux then decreases more slowly than the projected area, $\propto \mu$, assumed in \texttt{diskbb}. Using only the factor $\mu$ overestimates the apparent radius. Because our conversion formula depends on $\mu$, an uncertainty in the inclination propagates into $r_{\rm ISCO}$, unlike the \kubota formula.

\begin{figure}
\centerline{\includegraphics[width=0.9\columnwidth]{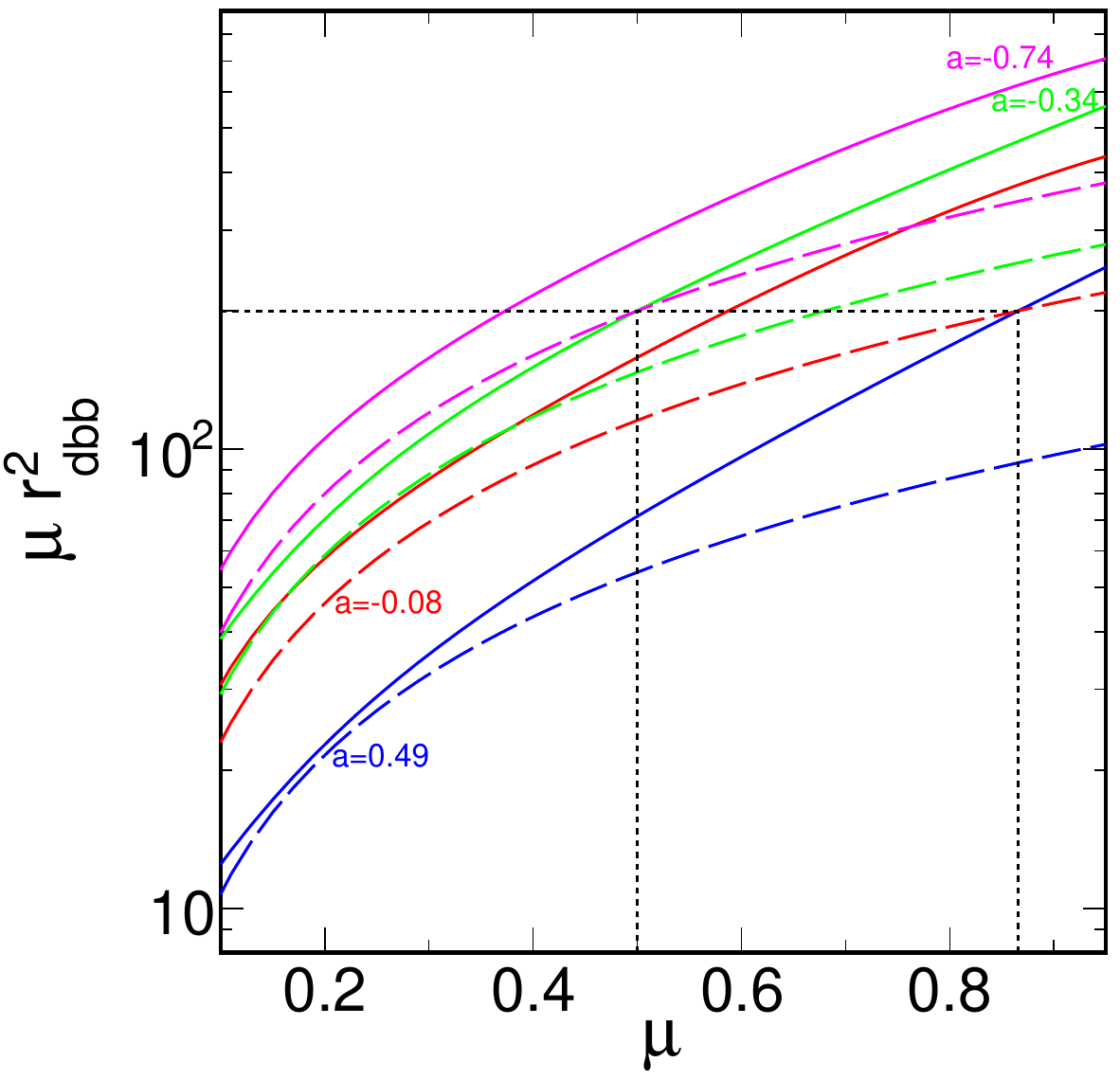}}
 \caption{Normalization-related quantity $\mu\,r_{\rm dbb}^2$, $\propto{\rm N}_{\rm dbb}\,d^2$, as a function of $\mu$ for $a=-0.74$ (magenta), $-0.34$ (green), $-0.08$ (red), and 0.49 (blue) using the \kubota conversion (dashed lines) and Equation~(\ref{eq:fit}) (solid lines), assuming $\kappa=1$. The horizontal dotted line marks an (assumed) observed $\mu r_{\rm dbb}^2=200$ (i.e.\ $N_{\rm dbb}\,d^2/x^2=200\,R_{\rm g}^2$), and the vertical dotted lines mark $i=30^\circ$ and $60^\circ$. The inferred spin is the curve that crosses the horizontal line at the given inclination. For $i=60^\circ$, $a=-0.74$ (\kubota) and $-0.34$ (this work); for $i=30^\circ$, $a=-0.08$ (\kubota) and $0.49$ (this work).
}
\label{fig:norm}
\end{figure}

Figure~\ref{fig:norm} shows the consequences for spin estimates. If the inner radius derived from the \texttt{diskbb} normalization is identified with the ISCO, the spins obtained using the \kubota conversion and our method differ by $\Delta a\approx0.4$--$0.6$.

The relations of Equations (\ref{eq:fit})--(\ref{inversion}) were derived for locally isotropic emission in \texttt{kerrbb} (\texttt{lflag}=0), with the \texttt{diskbb} normalization interpreted using the projection factor $\mu$, which is the standard procedure. For locally limb-darkened emission following the Eddington law, $I \propto 2+3\mu$ \citep[\texttt{lflag}=1, see equation (D20) in ][]{Li05}, normalized so that the local flux is unchanged, the factor $\mu$ in this interpretation has to be replaced by $\mu\,(0.5+0.75\,\mu)$, i.e.\ $N_{\rm dbb}=A\,(R_{\rm dbb}/d)^2\,\mu\,(0.5+0.75\,\mu)$. With this replacement, the apparent radii $r_{\rm dbb}$ obtained for \texttt{lflag}=0 and 1 differ by less than 2\% in all tested cases (for the test we considered $a=0$ and $0.998$, and $0.02 \le \mu \le 0.98$), except for small $\mu$ at $a=0.998$, where the difference grows up to between $r_{\rm dbb}=3.3$ for \texttt{lflag}=0 and $4.2$ for \texttt{lflag}=1 at $\mu = 0.02$; this is consistent with the statement of \citet{Li05} that limb darkening is most important for nearly edge-on disks.

\section{Discussion}
\label{discussion}

We stress that the correction of Equations (\ref{eq:fit}--\ref{eq:appr}) should be used only if the disk's inner radius is at the ISCO. If the disk is truncated at a $R_{\rm tr}>R_{\rm ISCO}$, this correction is not valid. This is because, in general, the zero-stress boundary condition does not apply above the ISCO. Furthermore, any magnetic stresses at the ISCO should be negligible. If they are not, the disk's inner edge can be at the magnetosonic radius rather than the ISCO, e.g., \citet{Sadowski09, Rule25, Lancova26}, and emission below the ISCO can then be important, e.g., \citet{Mummery24}. 

The correction factor approaches unity for $R_{\rm tr}\gg R_{\rm ISCO}$, which can occur in the hard spectral state of BH X-ray binaries \citep{DGK07}. A major advantage of the {\tt diskbb} model is that it can be used at such radii because it neglects the no-torque inner boundary. 

On the other hand, we advocate using GR disk models instead of {\tt diskbb} with a correction factor for disks extending to the ISCO. The simplest of such models is {\tt kerrbb}, which assumes a thin disk and neglects radiative transfer effects \citep{Li05}. A caveat is that the BH mass and/or distance must be known. Otherwise, models with scaled $M$, $d$, and $\dot M$ yield identical results:
\begin{equation}
    F_{\tt kerrbb}(E, M, d, \dot M)=F_{\tt kerrbb}(E, q M, q d, q^2 \dot M)
\end{equation}
for any $q>0$. There is also a model including radiative transfer, {\tt bhspec} \citep{Davis05, Davis06}, and a model taking into account both radiative transfer and the finite disk thickness, {\tt slimbh} \citep{Sadowski09, Sadowski11b, Straub11}. Such models are preferred for determining BH spins. See also \citet{Zdziarski26b} for a discussion of caveats.

\section{Summary}
\label{summary}

We have analyzed correction factors needed to account for the lack of the inner boundary term in the popular {\sc XSPEC} model {\tt diskbb} \citep{Mitsuda84, Makishima86}. We find that the published correction factors to the inner disk radii (\kubota; \citealt{Zimmerman05}) are significantly inaccurate because they neglect relativistic effects. 

We have derived a new, accurate formula for correcting the disk inner radius, Equations (\ref{eq:fit}--\ref{eq:appr}). The formula is based on fitting GR disk spectra (using {\tt kerrbb}; \citealt{Li05}) with {\tt diskbb} spectra; see Figures \ref{fig:fitE}--\ref{fig:norm}. The formula depends on the disk inclination.

The new formula can improve the accuracy of spin determination based on X-ray disk continuum spectra. However, we still advocate using full GR disk models, such as {\tt kerrbb}, {\tt bhspec}, or {\tt slimbh}. 

\section*{Acknowledgements}
AAZ and AN were supported by the Polish National Science Center through grants 2023/48/Q/ST9/00138 and 2025/59/B/ST9/01180, and AC and AN by the grant 2023/50/A/ST9/00527. AAZ was supported by the International Space Science Institute (ISSI) in Bern, through the ISSI International Team project ``What are the spins of stellar-mass black holes?'' (ISSI Team project \#25-660). The functional form and coefficients of Equation (8) were obtained with the help of Claude (Anthropic), and verified by the authors.

\bibliographystyle{aasjournalv7}
\bibliography{allbib.bib} 

\end{document}